\documentclass[12pt]{article}

\usepackage[margin=1in]{geometry}

\usepackage{setspace}
\usepackage{subcaption}
\usepackage{tikz}
\usepackage{amsmath}
\usepackage{amsfonts}
\usepackage{algorithm2e}
\usepackage{bm}
\usepackage[hyphens]{url}
\usepackage{multirow}

\usepackage[scaled]{helvet}

\usepackage{hyperref}
\usepackage{comment}

\usepackage{graphicx} 

\usepackage{lineno}

\usepackage[most]{tcolorbox}

\definecolor{mrcblue}{RGB}{63,72,185}
\definecolor{mrcred}{RGB}{232,77,103}
\definecolor{mrcdark}{RGB}{49,49,49}

\newtcolorbox[auto counter]{mrcbox}[2][]{
  colback=mrcblue!6,
  colframe=mrcblue!6,
  boxrule=0pt,
  arc=6mm,
  left=20pt, right=20pt, top=20pt, bottom=20pt,
  toptitle=22pt,        
  bottomtitle=0pt,      
  breakable,
  parbox=false,
  before skip=24pt,
  after skip=20pt,
  coltitle=black,
  fonttitle=\bfseries,
  title={Box~\thetcbcounter: #2},
  #1
}

\newtcolorbox{abstractbox}{
  colback=gray!10,
  colframe=gray!10, boxrule=0pt, arc=6mm,
  left=25pt, right=25pt, top=20pt, bottom=20pt,
  after skip=0pt
}

\usepackage{mdframed}
\usepackage{newfloat}
\usepackage{caption}

\DeclareFloatingEnvironment[
  fileext=lob,
  listname={List of Boxes},
  name=Box,
  placement=tbp
]{textbox}

\usepackage{titling}
\posttitle{\end{center}\vspace{-4mm}}  

\hypersetup{hidelinks}

\usepackage[backend=biber, style=nature, intitle=true]{biblatex}

\AtEveryBibitem{%
  \clearfield{url}\clearfield{urlyear}\clearfield{issn}%
  \clearfield{isbn}%
  \clearlist{language}\clearfield{note}\clearfield{month}%
  \ifentrytype{incollection}{}{\clearname{editor}}%
  \iffieldundef{pages}{}{\clearfield{doi}}%
}
\usepackage{booktabs}
\usepackage{tabularx}

\usepackage[blocks]{authblk}

\renewcommand\Affilfont{\small}
\makeatletter
\renewcommand\AB@affilsepx{\qquad\protect\Affilfont}
\makeatother

\newcolumntype{R}{>{\raggedright\arraybackslash}X}

 \usepackage{calc}
\newcommand{\annotterm}[3]{
  \begin{tabular}[t]{@{}c@{}}
    $#2$ \\[-2pt]                                   
    {\color{#1}\rule{\widthof{$#2$}}{1.2pt}} \\[-4pt] 
    {\fontsize{8pt}{0pt}\selectfont\bfseries\color{#1}#3}                  
  \end{tabular}%
}

\definecolor{colTask}{HTML}{304ABD} 
\definecolor{colSpace} {HTML}{EE4266} 
\definecolor{colTime}  {HTML}{EE4266} 
\definecolor{colEnergy}{HTML}{EE4266} 
\definecolor{colData}  {HTML}{EE4266} 

\DeclareCiteCommand{\citenum}
  {}
  {\printfield{labelnumber}}
  {}
  {\usebibmacro{postnote}}

\makeatletter
\renewcommand{\@maketitle}{%
  \newpage
  \vspace*{0.2em}
  {\centering
   \setlength{\parskip}{0pt}%
   {\LARGE \@title \par}
   \vskip 1.5em
   {\large \lineskip .5em
     \begin{tabular}[t]{c}\@author\end{tabular}\par}%
  \par}}
\makeatother

\appto{\bibsetup}{\emergencystretch=3em}

\title{
\fontsize{22pt}{24pt}\selectfont
\textbf{Space, time, energy, and data: \\
\fontsize{18.5pt}{24pt}\selectfont
A multi-resource cost framework for neural computation}
}

\author[1,\S,*]{Eivinas~Butkus}
\author[2,3]{Jascha~Achterberg}
\author[4,5,\S]{Vijay~Balasubramanian}
\author[6]{Nicholas~M.~Blauch}
\author[4,\S]{Pratik~Chaudhari}
\author[4,\S]{Joshua~I.~Gold}
\author[7,\S]{Thomas~L.~Griffiths}
\author[8]{Tim~C.~Kietzmann}
\author[9]{Grace~W.~Lindsay}
\author[10,\S]{Xaq~Pitkow}
\author[11]{Paul~R.~Schrater}
\author[12,\S]{David~J.~Schwab}
\author[4,\S]{Alan~A.~Stocker}
\author[13]{Xue-Xin~Wei}
\author[1,\S]{Zhuofan~Ying}
\author[1,\S]{Richard~Zemel}
\author[1,\S,*]{Nikolaus~Kriegeskorte}

\affil[1]{Columbia~University}
\affil[2]{University~of~Cambridge}
\affil[3]{Callosum}
\affil[4]{University~of~Pennsylvania}
\affil[5]{Santa Fe Institute}
\affil[6]{NVIDIA}
\affil[7]{Princeton~University}
\affil[8]{Osnabrück~University}
\affil[9]{New~York~University}
\affil[10]{Carnegie~Mellon~University}
\affil[11]{University~of~Minnesota}
\affil[12]{CUNY~Graduate~Center}
\affil[13]{The~University~of~Texas~at~Austin}

\affil[$\S$]{NSF~AI~Institute~for~Artificial~and~Natural~Intelligence\vspace{1em}}
\affil[*]{\textnormal{Corresponding~authors:~ \texttt{eivinas.butkus@columbia.edu},~ \texttt{n.kriegeskorte@columbia.edu}}}

\begin{document}

\maketitle

\begin{abstractbox}
\noindent
Intelligence can be defined as the ability to achieve goals with limited and costly resources.
There are four broad categories of computational resources: space, time, energy, and data.
Understanding how limited resources shape natural intelligence is key to explaining brain computation.
Understanding how brains achieve so much with so little would also help us build more efficient AI.
Cognitive computational neuroscience has typically optimized neural network models according to task performance alone, or engaged a single resource at a time.
Here we propose a multi-resource cost (MRC) framework in which task performance is optimized jointly with cost components in several resource categories.
The MRC framework unifies separate research programs on individual resource costs and makes the interactions between them explicit.
This approach lets us ask which resources can substitute for others, why different species arrive at different solutions, and what neural mechanisms are viable under a given resource budget.
\end{abstractbox}

\section*{Introduction}\label{section:introduction}

\begin{figure}[t]
    \centering
    \vspace{12pt}
    \begin{minipage}{\linewidth}
    \textbf{a}\hspace{8cm}\textbf{b}
    \par
    \centerline{\includegraphics[trim={3cm 12cm 0cm 3cm}, clip, width=\linewidth]{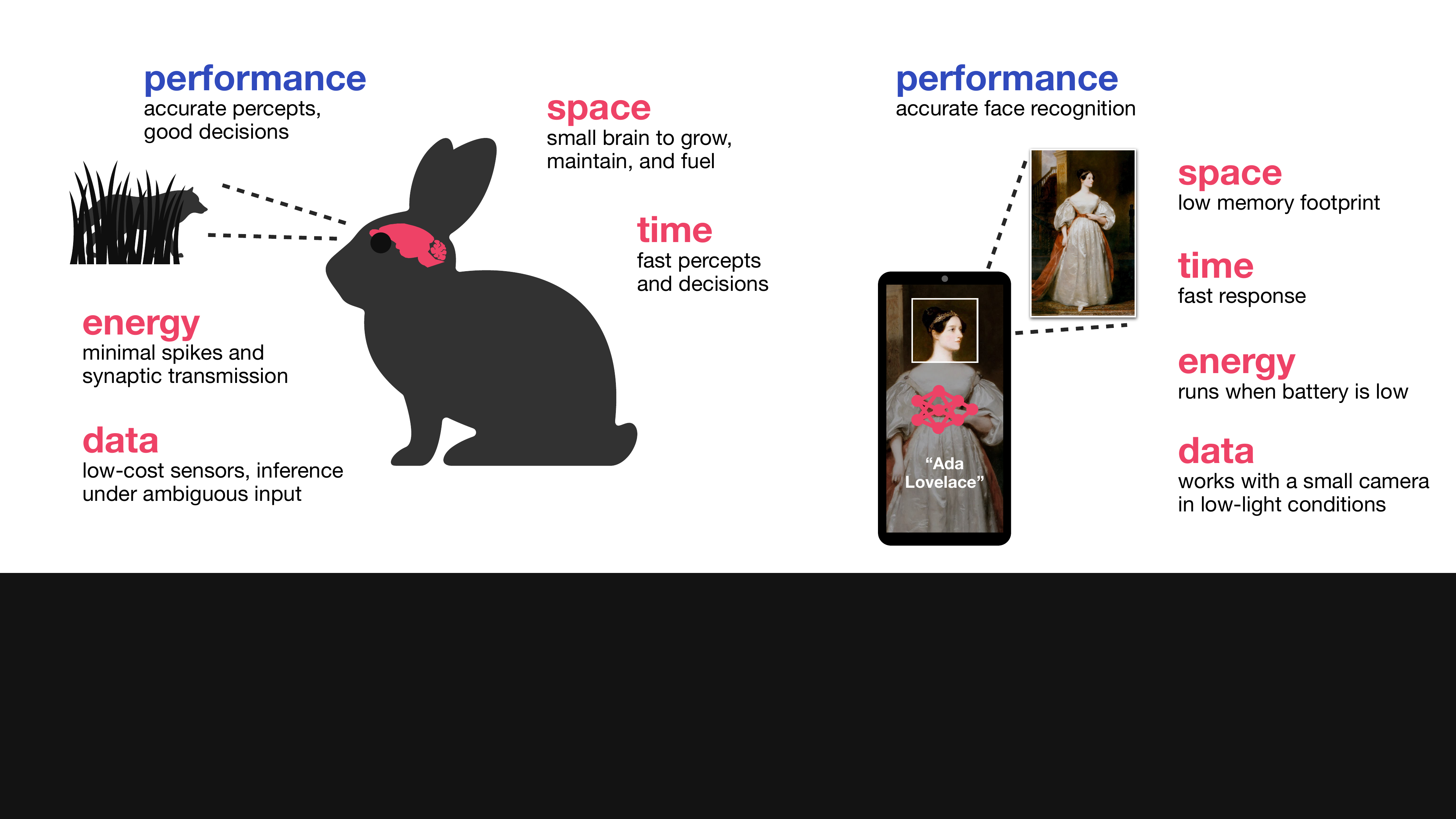}}
    \end{minipage}
    \begin{minipage}[t]{\linewidth}
        \textbf{c}\par\vspace{0pt}
        \includegraphics[trim={0cm 12cm 0cm 1cm}, clip, width=\linewidth]{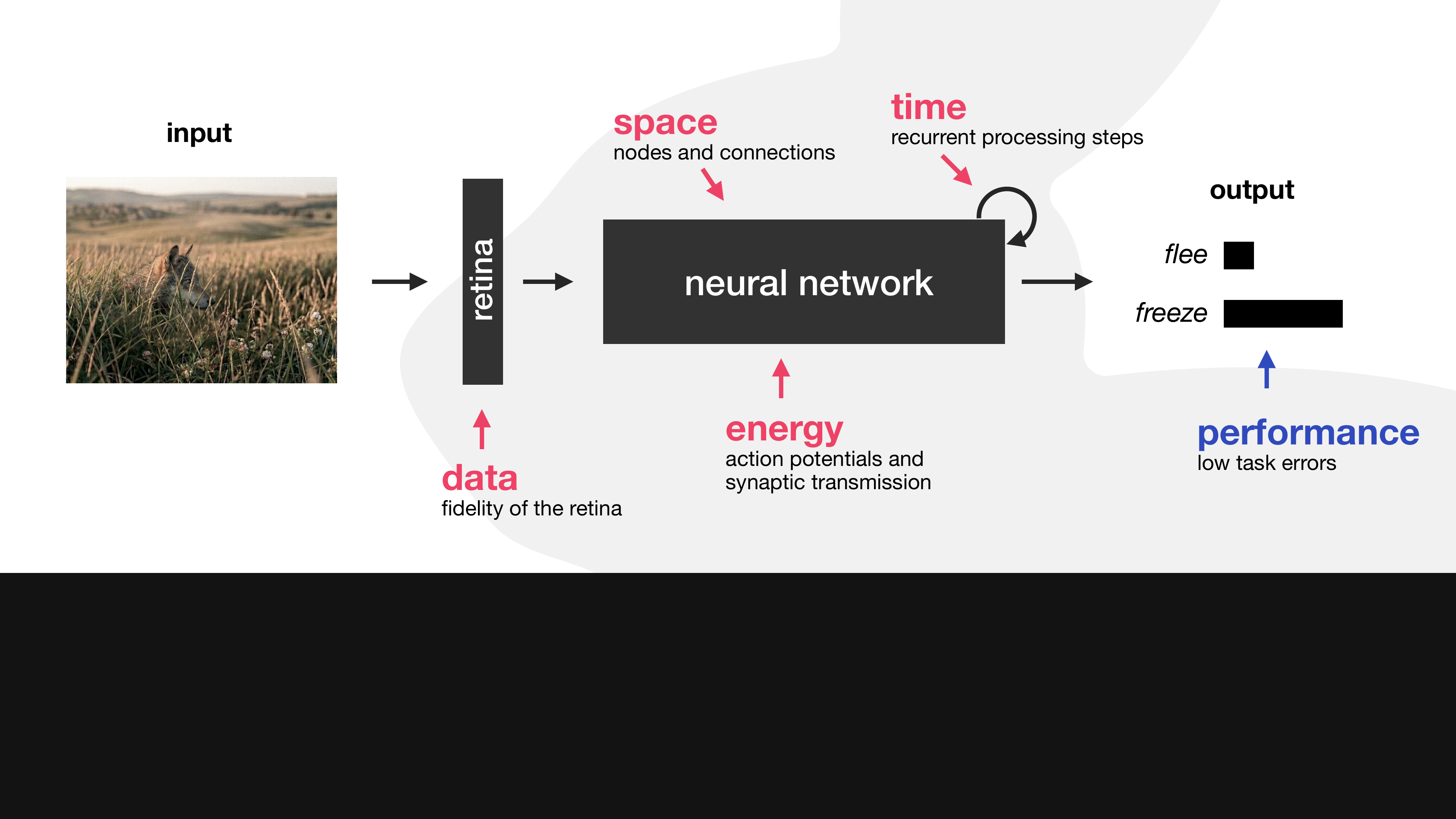}
    \end{minipage}
    \caption{
    \textbf{Intelligence is the ability to achieve goals under resource limitations.}
    \textbf{a}\
    Natural intelligence is shaped by selection to be efficient in space, time, energy, and data.
    An animal brain balances performance on ecologically relevant tasks against resource use.
    \textbf{b} \
    Artificial intelligence systems face similar constraints.
    For instance, a smartphone recognizing faces and objects with its camera has limited memory, may need to respond in real time, and may need to run on less power when the battery is low.
    \textbf{c} \
    High-level illustration showing where differentiable resource costs can be applied in a task-performing neural network model of the brain.
    }
    \label{fig:introduction}
\end{figure}

Intelligence can be defined as the ability to achieve goals with limited and costly resources
\autocite{simon1955behavioral,
simon1957models,
anderson_adaptive_1990,
russell1995provably,
gershman_computational_2015,
lieder_resource-rational_2020}.
Natural intelligence has limited space for neurons and supporting biological machinery \autocite{chklovskii_wiring_2002, chen_wiring_2006, perge2009optic,bullmore_economy_2012,perge2012axons}, limited energy for neural maintenance and signaling \autocite{laughlin_metabolic_1998,attwell2001energy,balasubramanian2015heterogeneity,sterling_principles_2015,levy2021communication,balasubramanian2021brain}, and limited time \autocite{thorpe1996speed, bogacz2006physics} and data \autocite{kersten2004object, koch2006much, tenenbaum2011grow} to learn, perceive, and make decisions.
Brains are optimized across evolution, development, and learning to work under these limitations, balancing performance on ecologically relevant tasks against the costs of space, time, energy, and data\autocite{cajal1999texture, sterling_principles_2015} (Fig.~\ref{fig:introduction}a).
A larger brain may support better inferences and decisions, but be prohibitively expensive to grow, carry, maintain, and fuel.
A faster brain may allow the prey to evade the predator, but fast parallel processing requires many neurons and can be energetically expensive.
Understanding a given brain therefore requires considering not only the tasks it solves, but also the resource costs that shape it\autocite{griffiths2020understanding, bosch2026umwelt}.

Artificial intelligence (AI) faces similar constraints.
AI has been rapidly expanding its capabilities by scaling up deep neural networks, along with the data and compute needed to train and run them \autocite{kaplan2020scaling}.
However, deploying AI in practice can mean working with tight resource budgets.
For example, a smartphone recognizing faces through its camera must work with limited memory, respond in real time, and conserve power when the battery is low (Fig.~\ref{fig:introduction}b).
Resource efficiency has long been a goal in engineering\autocite{han_deep_2016, hinton2015distilling, graves_adaptive_2016}.
To build efficient AI systems, we need a better understanding of how resource limitations shape intelligence and what solutions are possible given specific resource budgets.

Space, time, energy, and data each has had a long history of study in cognitive science and computational neuroscience.
Examples include wiring minimization\autocite{
chklovskii_wiring_2002,
chen_wiring_2006,
klyachko2003connectivity,
cherniak2004global,
koulakov2001orientation,perge2009optic,perge2012axons},
speed--accuracy trade-offs in evidence accumulation\autocite{
wickelgren1977speed,
gold2007neural,
ratcliff2008diffusion,
bogacz2006physics},
efficient and sparse coding under metabolic constraints\autocite{
barlow1961possible,
laughlin1981simple,
laughlin_metabolic_1998,
levy_energy_1996,
balasubramanian_metabolically_2001,
ratliff2010retina,
olshausen_emergence_1996,
wei2015principle},
ideal-observer analyses of perception from limited and noisy evidence\autocite{
knill2004bayesian,
geisler2011contributions},
and complexity--accuracy trade-offs in human inference\autocite{
tavoni2022human,
piasini2025occam,
parker2026suboptimal}.
However, most of this work has considered one resource at a time, in single neurons, small circuits, or simple tasks, where analysis is tractable.
Deep neural networks have made it possible to model more complex cognitive functions, such as object recognition from natural images\autocite{yamins_performance-optimized_2014,
khaligh-razavi_deep_2014, yamins_using_2016}, auditory processing\autocite{kell2018task}, language\autocite{schrimpf2021neural, tuckute2024driving}, motor control\autocite{sussillo2015neural}, spatial navigation \autocite{banino2018vector,cueva2018emergence,sorscher2019unified,wang2024time,wang2025remi}, and context-dependent decision-making\autocite{mante_context-dependent_2013, yang2019task}.
However, this line of work has also mostly optimized task performance alone, or has engaged a single resource category at a time\autocite{
blauch_connectivity-constrained_2022,
achterberg_spatially_2023,
margalit_unifying_2024,
lu_end--end_2025,
nayebi2018task,
kietzmann_recurrence_2019,
kar2019evidence,
spoerer_recurrent_2017,
spoerer2020recurrent,
ali_predictive_2022,
butkus2026attention,
lindsey2018unified,
orhan2020self,
zhuang2021unsupervised,
vong_grounded_2024,
}.

Treating resources in isolation misses important interactions \textit{between} them.
Consider visual recognition.
Could an animal achieve the same performance with a smaller visual system (space) that runs longer (time)?
How coarse can the retina be (data) if there is a large visual hierarchy to process the signal (space, energy)?
Can a deeper inference (time, energy) compensate for ambiguous evidence (data)?
To understand natural intelligence and build efficient artificial intelligence, we need to consider each candidate solution in light of \textit{all} its costs and benefits\autocite{griffiths2020understanding}.

We propose a multi-resource cost (MRC) framework for the design and optimization of neural network models, which treats all four resources jointly with task performance (Fig.~\ref{fig:introduction}c).
We suggest practical ways to optimize multiple resources and task performance using composite objectives, where component weights reflect the prices of different resources.
The MRC framework also proposes letting the network's structure (its units, connections, sensors, and processing steps) emerge through optimization under resource costs, rather than fixing it in advance.

Our framework can help explain how brains trade off resources to achieve sufficient performance, and why different species have evolved different solutions.
Because brains remain more efficient than current AI\autocite{zador_catalyzing_2023}, especially in their data and energy demands, the framework can also guide the design of efficient AI, mapping the space of possible architectures under varying resource budgets.
We first briefly review key insights from neuroscience, cognitive science, and AI about each resource, and how that resource has been modeled in deep neural networks using differentiable cost terms.
We then turn to the MRC framework.

\section*{Resource costs in neural computation}\label{section:resource-costs}

Resources are used on at least two timescales, \textit{learning} and \textit{inference}.
Here we focus on inference---the resources used to arrive at a single percept or decision---and leave learning costs for future work.

Note also that efficiency is meaningful only relative to a task.
Tasks can be narrow and supervised, such as object recognition from labeled images, or broad and self-supervised, such as predicting upcoming sensory input or learning representations of natural inputs without labels\autocite{balestriero2023cookbook, zhuang2021unsupervised}.
Each resource cost reviewed below is combined with a task objective $\mathcal{L}_\text{task}$ (most simply as a weighted sum; Box~\ref{box:pareto}).

\subsection*{Space}\label{section:resource-costs:space}

Space costs scale with the volume of neural tissue, including neurons, dendrites, axons, synapses, and their supporting machinery.
In return, more neurons and synapses can implement more complex functions and store more knowledge about the world \autocite{sterling_principles_2015}.

Because space is costly and long connections are expensive to maintain, neural circuits are thought to minimize the length of axons and dendrites, an idea known as ``wiring economy''\autocite{cajal1999texture, cherniak1992local, chklovskii_wiring_2002, chen_wiring_2006}.
This principle has had notable successes.
For instance, the positions of neurons and ganglia in \textit{C. elegans} lie close to the layout that minimizes total wiring length\autocite{cherniak1994component, chen_wiring_2006}, and the diameters of individual axons in mammalian nerve tracts appear matched to the information rates they carry\autocite{perge2009optic, perge2012axons}.
At larger scales, wiring minimization accounts for the placement of cortical areas in primates\autocite{klyachko2003connectivity, cherniak2004global} and for functional topography within areas, including the structure of orientation maps\autocite{durbin1990dimension, koulakov2001orientation, chklovskii2004maps}.

\begin{figure}[t]
    \centering
    \begin{tikzpicture}
        \node[anchor=south west, inner sep=0] (img) at (0,0)
            {\includegraphics[trim={0cm 19.7cm 0cm 0cm}, clip, width=\linewidth]{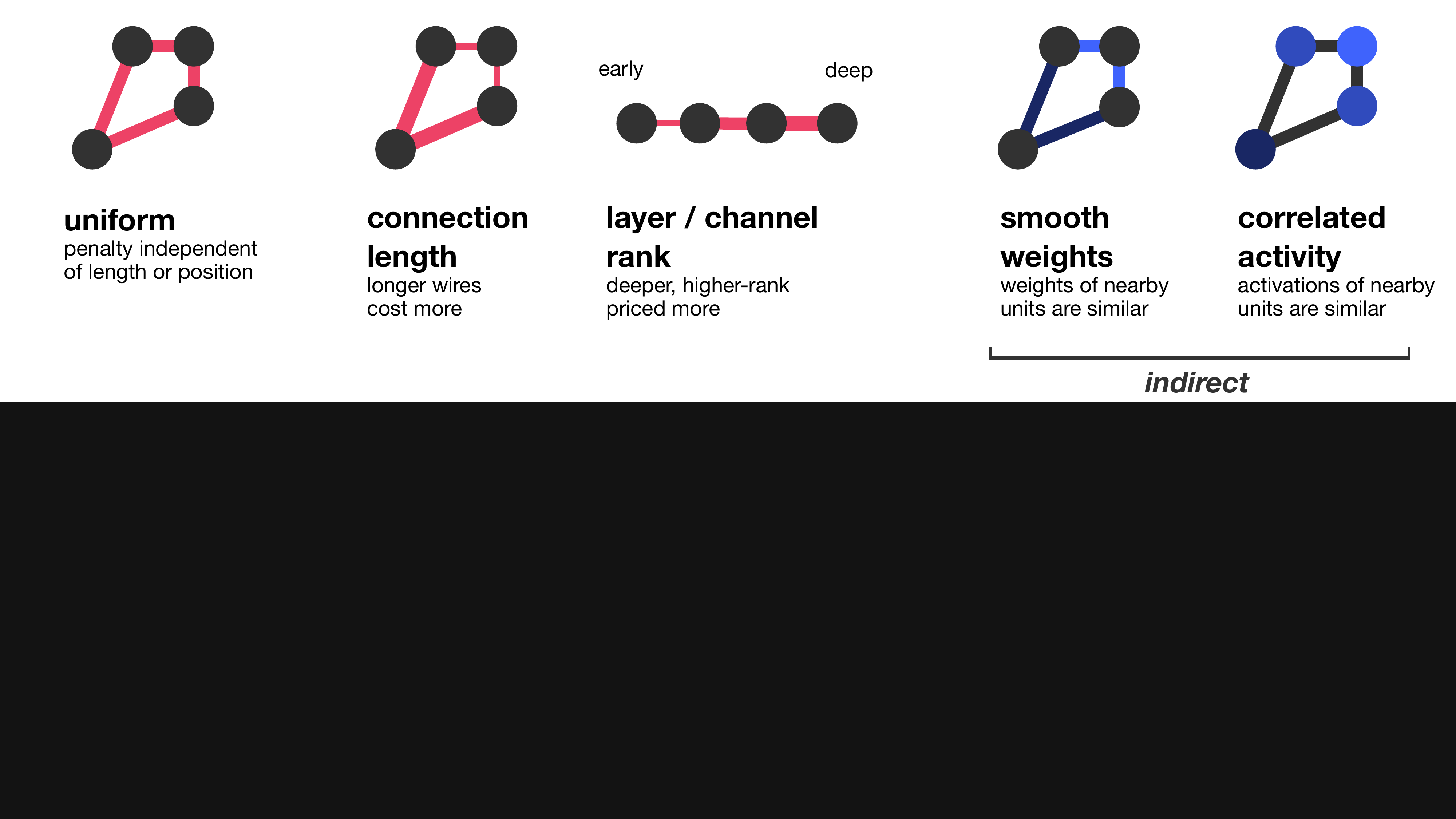}};
        \begin{scope}[x={(img.south east)}, y={(img.north west)}]
            \node[anchor=north west, font=\bfseries] at (0.02,1.0) {a};
            \node[anchor=north west, font=\bfseries] at (0.22,1.0) {b};
            \node[anchor=north west, font=\bfseries] at (0.65,1.0) {c};
        \end{scope}
    \end{tikzpicture}
    \caption{
    \textbf{Space.}
\textbf{a} \ 
A \emph{uniform} penalty prices every weight the same way independent of length or position, either by magnitude \autocite{krogh1991simple, loshchilov2017decoupled} or by mere existence \autocite{louizos2018learning}.
\textbf{b} \
Richer weight penalties depend on the \emph{length} of the connection\autocite{jacobs1992computational, blauch_connectivity-constrained_2022, achterberg_spatially_2023}, or the weight's
\emph{position within the architecture} (channel rank or layer index\autocite{butkus2026growingneuralnetworkbreadth}).
\textbf{c} \
Rather than penalizing weights directly,
\emph{indirect} costs encourage correlation between weights\autocite{lu_end--end_2025, deb2025toponets} or activity\autocite{margalit_unifying_2024} of nearby units.
}
\label{fig:space-costs}
\end{figure}

At the cognitive level, space costs translate to costs of representational complexity.
Human cognition is thought to rely on compression and abstraction, both of which reduce memory requirements \autocite{posner1968genesis, rosch1975cognitive, feldman2000minimization, chater2003simplicity, goodman2008rational}.
For example, recent computational work suggests that people dynamically trade fidelity for reduced representational cost by constructing compressed representations of tasks, plans, and environments\autocite{ho2022people, tavoni2022human}.
Space costs also limit working memory capacity\autocite{miller1956magical, cowan2001magical, luck1997capacity}.
Famously, ``chunking'' (recoding information into higher-order units) enables more items to be held within a fixed capacity by exploiting regularities in the input \autocite{miller1956magical, gobet2001chunking}.

For AI, space refers to the memory requirements of storing and running a deep neural network.
The parameters (``weights'') of an artificial network correspond roughly to synaptic connections in biological neural networks, and a network's memory requirements scale with its parameter count and precision.
Given enough data and training iterations, larger neural networks tend to achieve better performance.
This relationship between size and performance was already apparent after scaling up convolutional neural networks for vision\autocite{krizhevsky2012imagenet, simonyan2015very} and was later formalized in empirical ``scaling laws'' for language models\autocite{kaplan2020scaling, hoffmann2022training}.
However, the space costs of modern AI can be prohibitive, especially for edge devices such as phones, wearables, or neural implants.
These applications have motivated methods that reduce the number of weights, through pruning \autocite{han_learning_2015, liu_learning_2017}, distillation \autocite{hinton2015distilling, gou2021knowledge},
and neural architecture search \autocite{liu_progressive_2018}, or lower precision per weight through quantization \autocite{han_deep_2016, gholami2022survey}.

Penalizing large weights is a standard technique for training deep neural networks.
Although the typical motivation is regularization and better generalization, within cognitive computational neuroscience, weight penalties can serve as differentiable space costs (Fig.~\ref{fig:space-costs}).
In their simplest form, penalties on the weights are uniform: every weight is priced the same way, whether by magnitude \autocite{krogh1991simple, loshchilov2017decoupled} or by mere
existence \autocite{louizos2018learning} (Fig.~\ref{fig:space-costs}a). In conjunction with pruning, these penalties can help reduce the number of connections needed.

The cost can also depend on \textit{where} the two connected neurons are located in the network (Fig.~\ref{fig:space-costs}b).
For example, long connections can be penalized to reduce the total wiring length \autocite{jacobs1992computational}.
If the model embeds its units in space, the wiring-length costs can be estimated, e.g., as Euclidean distances, approximating wiring length in a physical implementation\autocite{blauch_connectivity-constrained_2022, achterberg_spatially_2023}.
Alternatively, weights can be penalized based on channel rank or layer index to reduce the breadth or depth of the emerging architecture\autocite{butkus2026growingneuralnetworkbreadth}.
Other work defines space costs indirectly, encouraging nearby units to have smoothly varying weights\autocite{lu_end--end_2025, deb2025toponets} or correlated activity \autocite{margalit_unifying_2024} (Fig.~\ref{fig:space-costs}c).

Much of this literature in cognitive computational neuroscience aims to reproduce the functional topography of cortex, where nearby units have similar selectivity.
Examples include pinwheel maps in V1 and face- and object-selective clusters in IT \autocite{blauch_connectivity-constrained_2022, margalit_unifying_2024, lu_end--end_2025, deb2025toponets}.
Beyond physical layout, space costs can also shape network topology (connectivity structure).
For instance, penalizing connections by their length and communicability makes recurrent networks more modular and small-world \autocite{achterberg_spatially_2023}.

\subsection*{Time}\label{section:resource-costs:time}

For biological intelligence, taking too long to perceive or act can be catastrophic---say, when evading a predator, or navigating a busy intersection.
Even when stakes are low, there are always opportunity costs.
The brain's capacity for parallel processing is finite, so time spent on one computation is withheld from another.
There is thus strong selection pressure favoring speed.

However, speed is often in tension with accuracy\autocite{wickelgren1977speed, bogacz2006physics}.
Computation in biological neural networks takes time as signals propagate, evidence is accumulated, and competing hypotheses and plans are evaluated.
Terminating these processes early can degrade performance.
In vision, time-resolved decoding of neural activity reveals that representations develop over time, with object identity becoming explicitly represented (in the sense of linear decodability) within 100 ms \autocite{hung2005fast, carlson2013representational, cichy2014resolving, kietzmann_recurrence_2019}. Challenging images recruit additional recurrent processing \autocite{kar2019evidence, spoerer2020recurrent}.
In decision-making, evidence often builds up over time toward a commitment, which can be modeled as noisy evidence integration to a threshold \autocite{gold2007neural, ratcliff2008diffusion, drugowitsch2012cost, tajima2016optimal}.

Response times have been a central source of evidence for and against theories in cognitive psychology for well over a century\autocite{luce1986response, donkin2018response}.
Classic work has found that choice reaction time grows with the number of alternatives\autocite{merkel1885}, and linearly with the information the stimulus conveys, measured in bits\autocite{hick1952rate, hyman1953stimulus}.
More recent work has moved beyond simply measuring how long mental processing takes to consider how that time should be allocated by a rational agent.
Examples include optimal sampling of the environment \autocite{vul2014one, callaway2021fixation} and choosing which options to evaluate during planning \autocite{callaway2022rational}.
Considerations of time can also shape cognitive architecture itself.
For instance, the ``dual-process'' distinction\autocite{evans2013dual} between a fast, error-prone mode of thinking and a slow, accurate one can be derived as a resource-rational solution to allocating decision time\autocite{milli2021rational}.

\begin{figure}[t]
    \centering
    \begin{tikzpicture}
        \node[anchor=south west, inner sep=0] (img) at (0,0)
            {\includegraphics[trim={0cm 18.7cm 0cm 0cm}, clip, width=\linewidth]{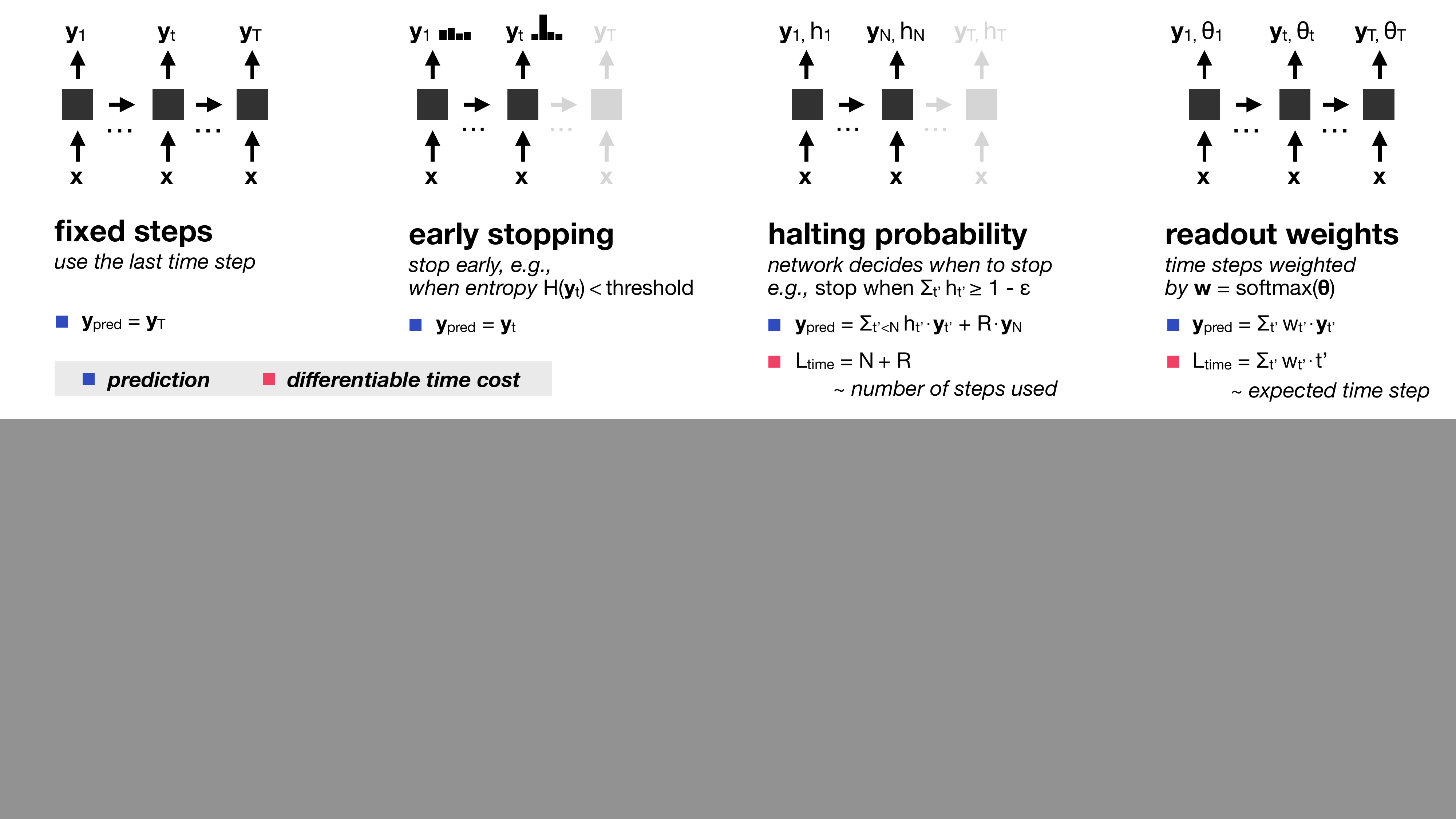}};
        \begin{scope}[x={(img.south east)}, y={(img.north west)}]
            \node[anchor=north west, font=\bfseries] at (0.00,1.0) {a};
            \node[anchor=north west, font=\bfseries] at (0.23,1.0) {b};
            \node[anchor=north west, font=\bfseries] at (0.485,1.0) {c};
            \node[anchor=north west, font=\bfseries] at (0.75,1.0) {d};
        \end{scope}
    \end{tikzpicture}
\caption{
    \textbf{Time.}
    \textbf{a} \
    Time is usually engaged by training and running a recurrent neural network for a \emph{fixed} number of steps, with no explicit time cost.
    A time cost can be incorporated implicitly by making the task cost a weighted sum of the error costs evaluated at each time step (see main text for details).
    \textbf{b} \
    A recurrent neural network with non-zero weights on the errors of earlier time steps can be terminated early, e.g., based on entropy of the prediction, thereby capturing the speed--accuracy trade-off
    \autocite{spoerer2020recurrent}.
    \textbf{c} \ 
    Adaptive computation time (ACT) introduces a differentiable time cost, where the network emits a continuous halting probability at each step \autocite{graves_adaptive_2016}.
    The objective includes the number of steps used $N$, but only the remainder $R = 1 - \sum_{t'=1}^{N-1} h_{t'}$  carries the gradient.
    \textbf{d} \
    One can combine the per-step outputs using \textit{readout weights}\autocite{butkus2026growingneuralnetworkbreadth}, where the time cost is defined as the expected readout time step.
    Steps whose readout weights are driven to zero can be pruned, so the number of steps emerges through optimization.
    Readout weights can be computed per input, letting harder inferences draw on later time steps.
    }
    \label{fig:time-costs}
\end{figure}

Modern AI systems face similar speed--accuracy trade-offs.
In efficient deep learning, latency measured on the target hardware has been made differentiable through a learned latency model and optimized jointly with accuracy\autocite{cai2018proxylessnas}.
More recently, the trade-off has become central to large language models through inference-time scaling\autocite{snell2025scaling, wu2025inference}.
Rather than commit to a single forward pass, a model can spend more computation at inference---reasoning through more steps\autocite{wei2022chain}---and reach higher accuracy.

In cognitive computational neuroscience, time has mostly been engaged through recurrent neural networks \autocite{spoerer_recurrent_2017, kietzmann_recurrence_2019, kar2019evidence, spoerer2020recurrent, van2020going, thorat2021categoryorthogonal, kar2021fast} (Fig.~\ref{fig:time-costs}).
These networks are usually trained for a fixed number of time steps (Fig.~\ref{fig:time-costs}a).
An implicit way to incorporate time pressure is to define the task cost as a weighted sum of the errors across time steps, encouraging the model to converge to the correct answer sooner\autocite{spoerer2020recurrent}.
For instance, each step's error could be weighted by the probability that the answer is used at that moment.
If an animal facing a predator may be forced to act at any moment with a constant probability per time step, the error weights decay geometrically over time (exponentially in continuous time); the faster the decay, the higher the implicit price of time.
When trained with non-zero error weights on earlier time steps, the recurrent computation can also be terminated early based on a confidence threshold (Fig.~\ref{fig:time-costs}b).
Such models can trade speed for accuracy, computing longer when higher confidence is required or when the image is harder, and can predict human reaction times across images in a categorization task \autocite{spoerer2020recurrent}.

Defining an explicit differentiable cost for time is complicated by the fact that the number of steps is a discrete quantity.
Approaches like adaptive computation time (ACT)\autocite{graves_adaptive_2016}  and PonderNet\autocite{banino2021pondernet} overcome this challenge by  penalizing the number of steps so a recurrent network learns when to stop an iterative recurrent computation (Fig.~\ref{fig:time-costs}c).
A related idea is to define the output as a linear aggregate of the outputs at different time steps and optimize ``readout weights'' (Fig.~\ref{fig:time-costs}d).
The readout weights for later steps can then be penalized more strongly to encourage fast convergence\autocite{butkus2026growingneuralnetworkbreadth}.

\subsection*{Energy}\label{section:resource-costs:energy}

Brains are energetically expensive organs.
The human brain constitutes only $\sim$2\% of body mass, yet consumes $\sim$20\% of resting metabolic energy\autocite{rolfe1997cellular,balasubramanian2021brain}.
Within cortex, most of this energy is spent on neural signaling, including synaptic transmission, action potentials, and maintaining resting potentials\autocite{laughlin_metabolic_1998, attwell2001energy,
lennie2003cost, howarth_updated_2012,levy2021communication}.
Energy limitations are thus an important factor in neural design\autocite{niven2008energy, sterling_principles_2015}, and brains have evolved to use energy efficiently.

Traditional efficient coding proposed that the brain recodes sensory messages to reduce redundancy while preserving information\autocite{barlow1961possible}.
In a classic example, first-order interneurons in the fly's compound eye were found to match their contrast-response function to the cumulative distribution of contrast in natural scenes, thus maximizing information given a limited response range\autocite{laughlin1981simple}.
Later work made metabolic cost an explicit term in the objective, asking what code maximizes information per unit metabolic cost \autocite{levy_energy_1996, balasubramanian_metabolically_2001} and measuring that cost in real neurons \autocite{laughlin_metabolic_1998,balasubramanian2002test,perge2009optic,perge2012axons}.
Tighter metabolic budgets shift the optimal code away from uniform use of the response range toward sparser responses \autocite{balasubramanian_metabolically_2001,wang_efficient_2016}.
This, in turn, provides an energetic interpretation of sparse coding, where an activity penalty produces receptive fields resembling those of V1 simple cells \autocite{olshausen_emergence_1996}.

In cognitive science, it has been proposed that the computational demands of perception and cognition are experienced subjectively as mental effort \autocite{kurzban2013opportunity, shenhav2017toward, kool2018mental}.
Such effort has been linked to the magnitude of belief updates, which carries an information-theoretic cost \autocite{zenon2019information} and which can be grounded thermodynamically \autocite{ortega2013thermodynamics}.
Consistent with this idea, subjective effort during multiple object tracking has been shown to scale with the computation used by an adaptive inference algorithm\autocite{belledonne2026adaptive}.
However, whether the felt cost reflects biophysical metabolic expenditure or opportunity cost remains contested \autocite{otto2026cognitive}.
Others have focused on the cost of representational precision\autocite{woodford2020modeling}, where finer representations are thought to require more spikes \autocite{van2018resource}.

\begin{figure}[t]
\centering
    \begin{tikzpicture}
        \node[anchor=south west, inner sep=0] (img) at (0,0)
            {\includegraphics[trim={0cm 10.7cm 0cm 0cm}, clip, width=\linewidth]{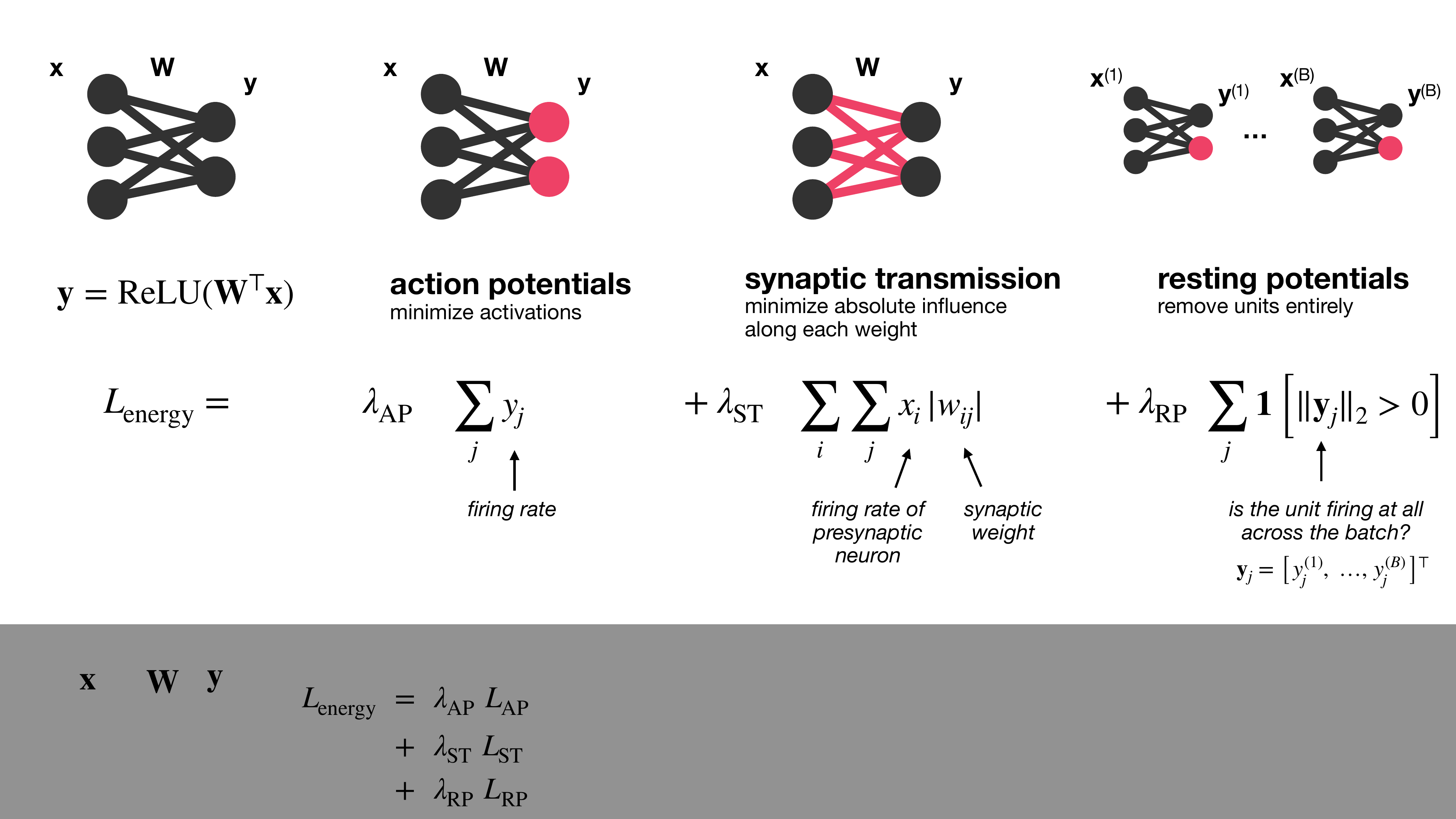}};
        \begin{scope}[x={(img.south east)}, y={(img.north west)}]
            \node[anchor=north west, font=\bfseries] at (0.00,0.5) {};
            \node[anchor=north west, font=\bfseries] at (0.23,1.0) {a};
            \node[anchor=north west, font=\bfseries] at (0.485,1.0) {b};
            \node[anchor=north west, font=\bfseries] at (0.71,1.0) {c};
        \end{scope}
    \end{tikzpicture}
    \caption{
    \textbf{Energy.}
    Consider a simple network $\mathbf{y} = \operatorname{ReLU}(\mathbf{W}^{\top}\mathbf{x})$, where $\operatorname{ReLU}(z) = \max(0, z)$ is applied elementwise, $\mathbf{x}$ is the vector of presynaptic firing rates, $\mathbf{y}$ the postsynaptic firing rates, and $\mathbf{W}$ the synaptic weights.
    Red marks where each cost is applied.
    \textbf{a} \
    The cost for action potentials corresponds to the sum of postsynaptic firing rates.
    \textbf{b} \
    The cost for synaptic transmission corresponds to the sum of absolute influence along each weight.
    \textbf{c} \
    The cost for resting potentials corresponds to the number of units that fire at all (practically, across $B$ examples in the batch).
    While the cost for resting potentials is not differentiable as written, it can be relaxed, either via group lasso penalty over activations\autocite{yuan2006model, alvarez2016learning}, or by stochastic gates that approximate $L_0$ directly\autocite{louizos2018learning}.
    Coefficients in the full objective  $\lambda_{\mathrm{AP}}, \lambda_{\mathrm{ST}}, \lambda_{\mathrm{RP}}$ can be set to preserve known ratios between cost components---e.g., to follow the $3:1:1$ signaling cost ratio for synaptic transmission, action potentials, and resting potentials \autocite{howarth_updated_2012}.
    These energy costs can be generalized to more complex architectures, such as multi-layer perceptrons or convolutional networks\autocite{butkus2026attention}.
    }
    \label{fig:energy-costs}
\end{figure}

Modern AI consumes electricity at an industrial scale\autocite{iea2026keyquestions}.
Two factors increase efficiency within the current paradigm.
The first is algorithmic: mixture-of-experts models activate only part of the network for each input\autocite{du2022glam}, and more efficient designs of the attention mechanism reduce costly data movement\autocite{dao2022flashattention, liu2024deepseek}.
The second factor is hardware: energy efficiency of AI supercomputers has improved roughly fivefold since 2019\autocite{pilz2025trends},  driven by reduced numeric precision\autocite{horowitz20141, gholami2022survey} and specialized matrix units\autocite{jouppi2017datacenter}, which cut both arithmetic and data-movement costs.
These factors can be used to cut energy per unit of capability, but aggregate demand has continued to rise.
Neuromorphic hardware\autocite{kudithipudi2025neuromorphic} has yet to scale, but it promises a different energy regime for artificial neural computation by mimicking the event-driven signaling and co-location of memory and computation in biological brains.

There is a growing appreciation that cognitive and neural models should include metabolic considerations\autocite{haueis_metabolic_2025}.
Previous work has used energetic penalties in the objective to demonstrate that predictive coding\autocite{ali_predictive_2022} and predictive remapping across saccades\autocite{nortmann2026predictive} may be a consequence of energy minimization.
Others have shown that attention, modeled as top-down multiplicative gain, can improve the energy efficiency of vision\autocite{butkus2026attention}, lending support to the long-standing view that selective attention helps manage a limited metabolic budget\autocite{carrasco2011visual}.

We can define a differentiable energy cost for each component of neural signaling (Fig.~\ref{fig:energy-costs}).
\textit{Action potentials} can be accounted for by interpreting the activations after the non-linearity as firing rates and penalizing their sum across units and time steps\autocite{gutzen2025dynvision, butkus2026attention} (Fig.~\ref{fig:energy-costs}a).
Capturing \textit{synaptic transmission} costs is trickier.
Penalizing the weights alone\autocite{sacramento_energy_2015} neglects the fact that transmission is input dependent.
Minimizing absolute preactivations\autocite{ali_predictive_2022, nortmann2026predictive} favors excitation--inhibition balance\autocite{gutzen2025dynvision} rather than low synaptic transmission cost, failing to account for excitatory and inhibitory synaptic influences that cancel out.
To account for both excitation and inhibition, the solution is to sum absolute synaptic activities (presynaptic activation times synaptic weight) across connections\autocite{butkus2026attention} (Fig.~\ref{fig:energy-costs}b).
Finally, \textit{resting potentials} (maintaining readiness of the cell to spike) should reflect the number of units that are used at all, regardless of how frequently they fire.
This cost can be captured by an $L_0$ norm over unit activations across inputs (Fig.~\ref{fig:energy-costs}c).
Note that action potential and synaptic transmission costs are meaningful only in the presence of noise (see \nameref{section:growing-a-network-under-multiple-resource-costs}).

\subsection*{Data}\label{section:resource-costs:data}

Data efficiency is usually discussed at the timescale of learning: how many examples does a system need to learn a task?
Humans can learn a new word or object category from a few examples, whereas generic artificial neural networks typically need many more \autocite{tenenbaum2011grow, griffiths2010probabilistic, lake2017building}---although networks trained on a child's visual and linguistic experience have recently challenged this view \autocite{vong_grounded_2024, orhan_learning_2024, lu2026adopting}.
Here we focus instead on data at the timescale of inference.

In the context of inference, the data resource concerns the \textit{quantity} and \textit{quality} of the evidence that supports a particular percept or decision.
Can a rabbit spot a predator from a single, coarse glimpse?
Can a forager decide when to leave a depleting food patch from a few noisy samples?

Biological intelligence makes good use of limited data.
The Bayesian brain hypothesis explains this efficiency in terms of the optimal combination of prior knowledge and present evidence\autocite{ernst2002humans, alais2004ventriloquist}---that is, inferences follow Bayes' rule \autocite{knill2004bayesian, geisler2011contributions, tenenbaum2011grow}.
The influence of prior assumptions is particularly evident when the assumptions are incorrect and cause perception or reasoning to fail.
A range of illusions\autocite{weiss2002motion, geisler2002illusions} and classical reasoning fallacies\autocite{oaksford1994rational, hahn2007rationality} are well explained as optimal inferences under priors that match the statistics of the environment but do not hold in the experiment \autocite{girshick2011cardinal}.
Beyond inference from a given set of sensory data, the Bayesian framework can explain how observers acquire sensory data in the first place.
For instance, fixations follow near-optimal paths derivable from ideal observer models in certain scenarios\autocite{najemnik_optimal_2005, hayhoe_eye_2005}.

Bayesian accounts view cognition from a normative perspective, describing what an animal \textit{should} do. This often neglects the computational costs of space, time, and energy, which in practice render optimal solutions intractable\autocite{peters2024does}.
A more comprehensive rational analysis must take all relevant costs into account\autocite{russell1995provably, gershman_computational_2015, lieder_resource-rational_2020}.

\begin{figure}[t]
    \centering
    \begin{tikzpicture}
        \node[anchor=south west, inner sep=0] (img) at (0,0)
            {\includegraphics[trim={0cm 10.7cm 0cm 0cm}, clip, width=\linewidth]{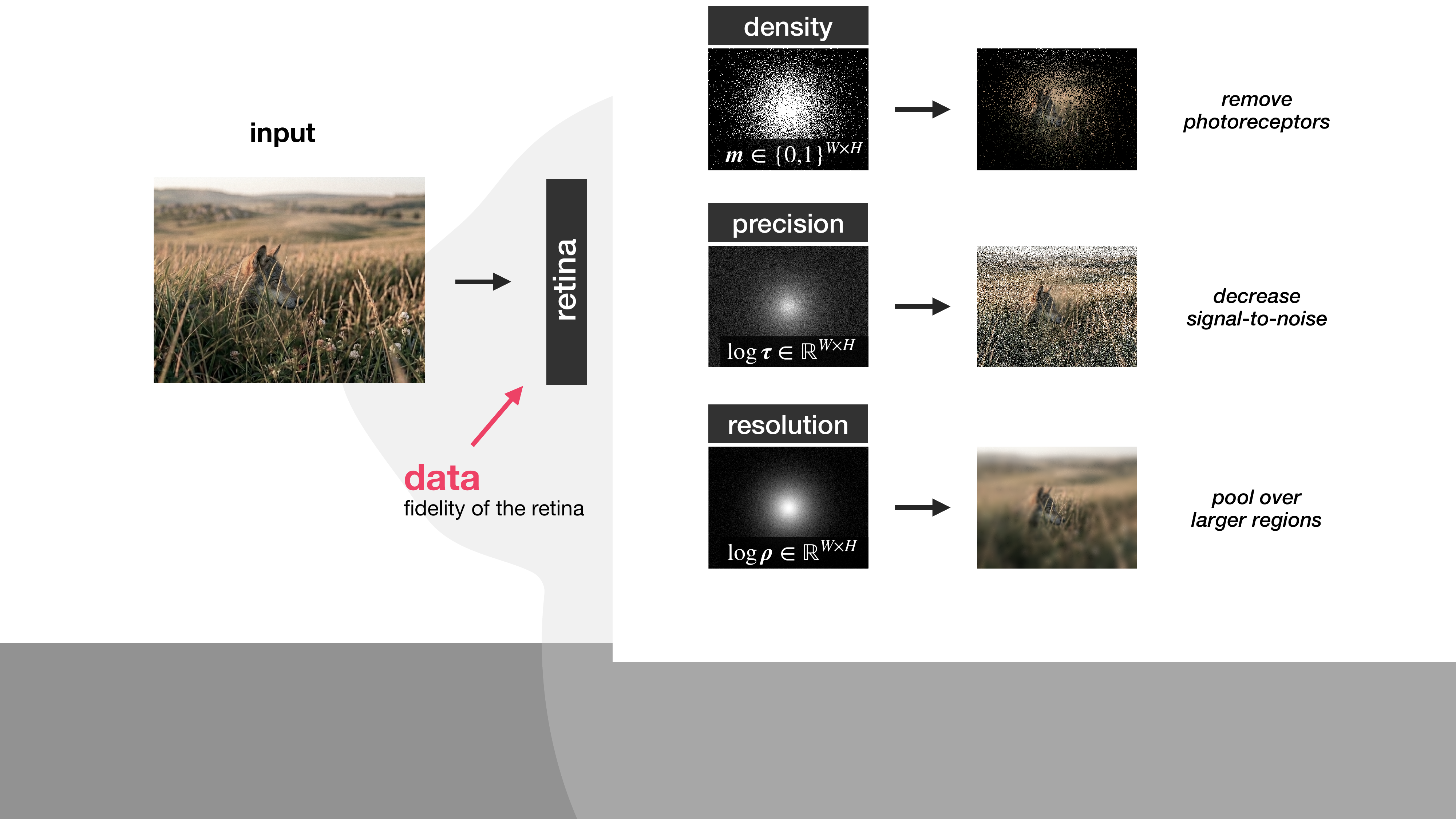}};
        \begin{scope}[x={(img.south east)}, y={(img.north west)}]
            \node[anchor=north west, font=\bfseries] at (0.44,1.0) {a};
            \node[anchor=north west, font=\bfseries] at (0.44,0.67) {b};
            \node[anchor=north west, font=\bfseries] at (0.44,0.32) {c};
        \end{scope}
    \end{tikzpicture}
    \caption{
    \textbf{Data.}
    Data at the timescale of inference refers to the quality and quantity of the evidence available for a single percept or decision.
    For tasks that involve visual inputs, the data cost can be operationalized by defining an optimizable ``retina'', where the cost scales with fidelity of the retina.
    We present three implementations.
    \textbf{a} \
    The retina applies an optimizable binary mask over the image.
    Removing units entirely (setting mask elements to $0$) reduces the cost.
    Note that making this cost differentiable requires continuous relaxation techniques.
    \textbf{b} \
    The retina introduces noise to the input image, where precision parameters are set by optimization and decreasing precision reduces the cost.
    \textbf{c} \
    The retina controls the resolution of the image, where each unit in the retina pools across a region of the input with optimizable kernel widths.
    Pooling over larger regions by using larger kernels reduces the cost.
    }
    \label{fig:data-costs}
\end{figure}

To optimize the data-efficiency of inference, we can impose a cost on the sensor array that scales with the quantity and quality of the evidence used for perception and decision-making.
For vision, for example, this approach could involve pricing the density, precision, or resolution of an optimizable retina (Fig.~\ref{fig:data-costs}).
Backpropagation has already been used to optimize foveal sampling in the retina\autocite{cheung_emergence_2017} and distinct retina-vs-cortex representations\autocite{lindsey2018unified}.
However, in those studies the retina's size was set by hand, as a constraint, rather than as a cost to be optimized alongside task optimization.
The cost could count the photoreceptors (loosely, image pixels), with a continuous relaxation making the count differentiable (Fig.~\ref{fig:data-costs}a).
The optimization procedure would select a subset of them.
Similarly, we could price the precision (Fig.~\ref{fig:data-costs}b) or resolution (Fig.~\ref{fig:data-costs}c) of each retinal unit.
Sensor fidelity, in turn, shapes the downstream computation needed to reach a given level of performance, so data costs cannot be considered in isolation from space, time, and energy.

\section*{The multi-resource cost framework}\label{section:mrc-framework}

Engaging space, time, energy, and data one at a time in neural network modeling has produced many valuable insights.
However, brains face all four pressures at once\autocite{sterling_principles_2015}, and single-resource accounts cannot capture interactions between resources.
Motivated by this consideration, we propose the MRC framework, which rests on two principal commitments:

\begin{enumerate}
    \item
    \textbf{Capture multiple resource costs in a joint objective.}
    Space, time, energy, and data costs can trade off or couple.
    A circuit that looks wasteful in one respect can be efficient in another. Explaining a circuit's design requires joint consideration of all its costs and benefits. Models, therefore, should be optimized using composite multi-resource objectives that capture the overall value of each candidate solution.
    \item
    \textbf{Let the architecture emerge through optimization.}
    Rather than deciding the architecture in advance, the optimization process should be free to discover it, including the number of units and connections (space), the number of processing steps (time), the activity of the network (energy), and the fidelity of the sensors (data).
\end{enumerate}

\begin{figure}[ht!]
    \centering
    \vspace{12pt}
    \begin{minipage}[t]{\linewidth}
        \textbf{a}\par
        \noindent\hspace{0.08\linewidth}%
        \resizebox{0.8\linewidth}{!}{%
            $\mathcal{L} =$\;
            \annotterm{colTask}{\lambda_{\text{task}}\mathcal{L}_{\text{task}}}{performance}\;$+$\;
            \annotterm{colSpace}{\lambda_{\text{space}}\mathcal{L}_{\text{space}}}{space}\;$+$\;
            \annotterm{colTime}{\lambda_{\text{time}}\mathcal{L}_{\text{time}}}{time}\;$+$\;
            \annotterm{colEnergy}{\lambda_{\text{energy}}\mathcal{L}_{\text{energy}}}{energy}\;$+$\;
            \annotterm{colData}{\lambda_{\text{data}}\mathcal{L}_{\text{data}}}{data}%
        }
    \end{minipage}
    \par\vspace{0.5em}
    \begin{minipage}[t]{\linewidth}
        \textbf{b}\par
        \centering
        \includegraphics[trim={0.2cm 14cm 0.2cm 0.5cm}, clip,
                         width=0.85\linewidth]{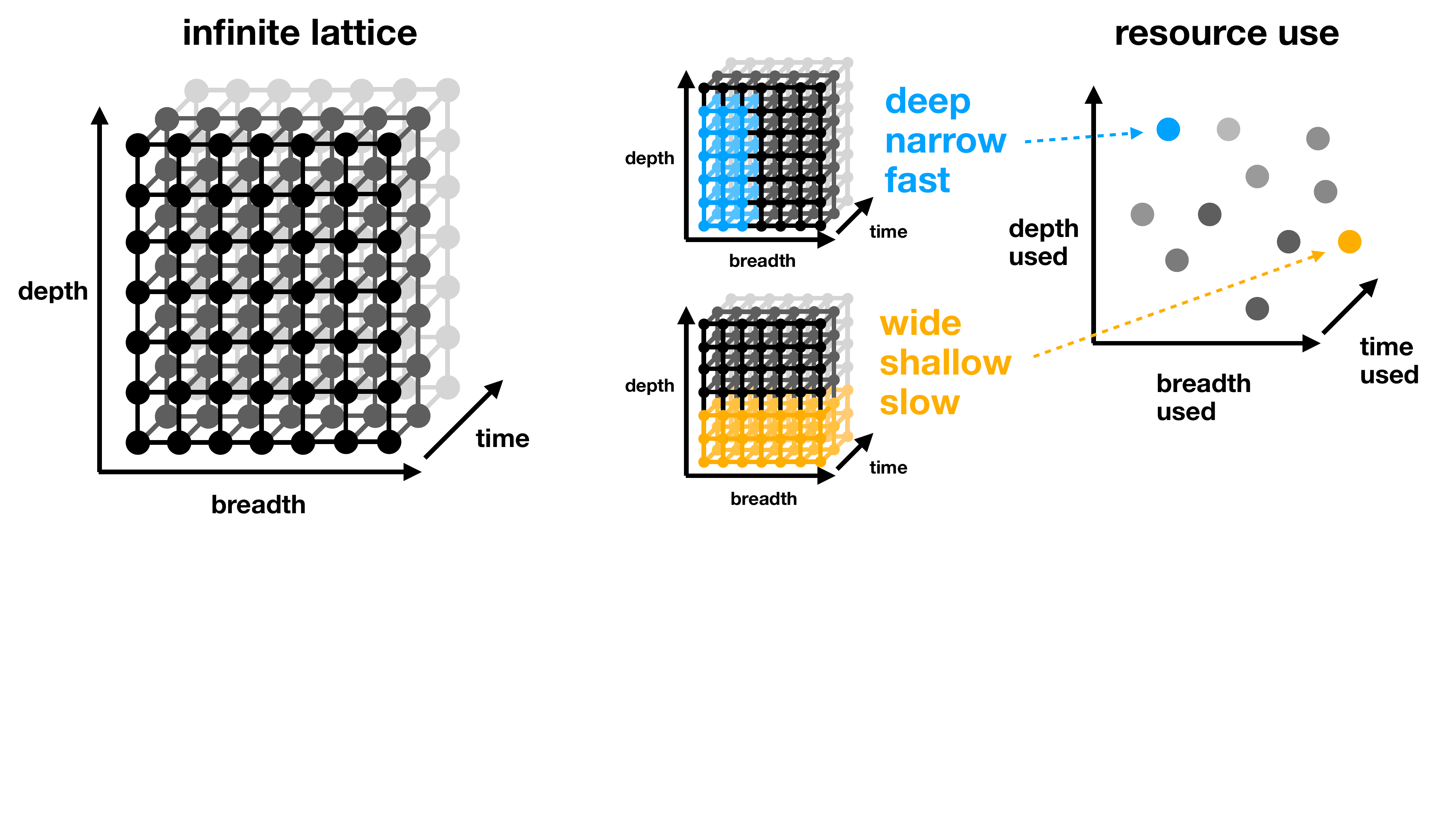}
    \end{minipage}
    \par\vspace{0.5em}
    \begin{minipage}[t]{\linewidth}
        \textbf{c}\par
        \centering
        \includegraphics[trim={12cm 1cm 6cm 0cm}, clip,
                         width=0.6\linewidth]{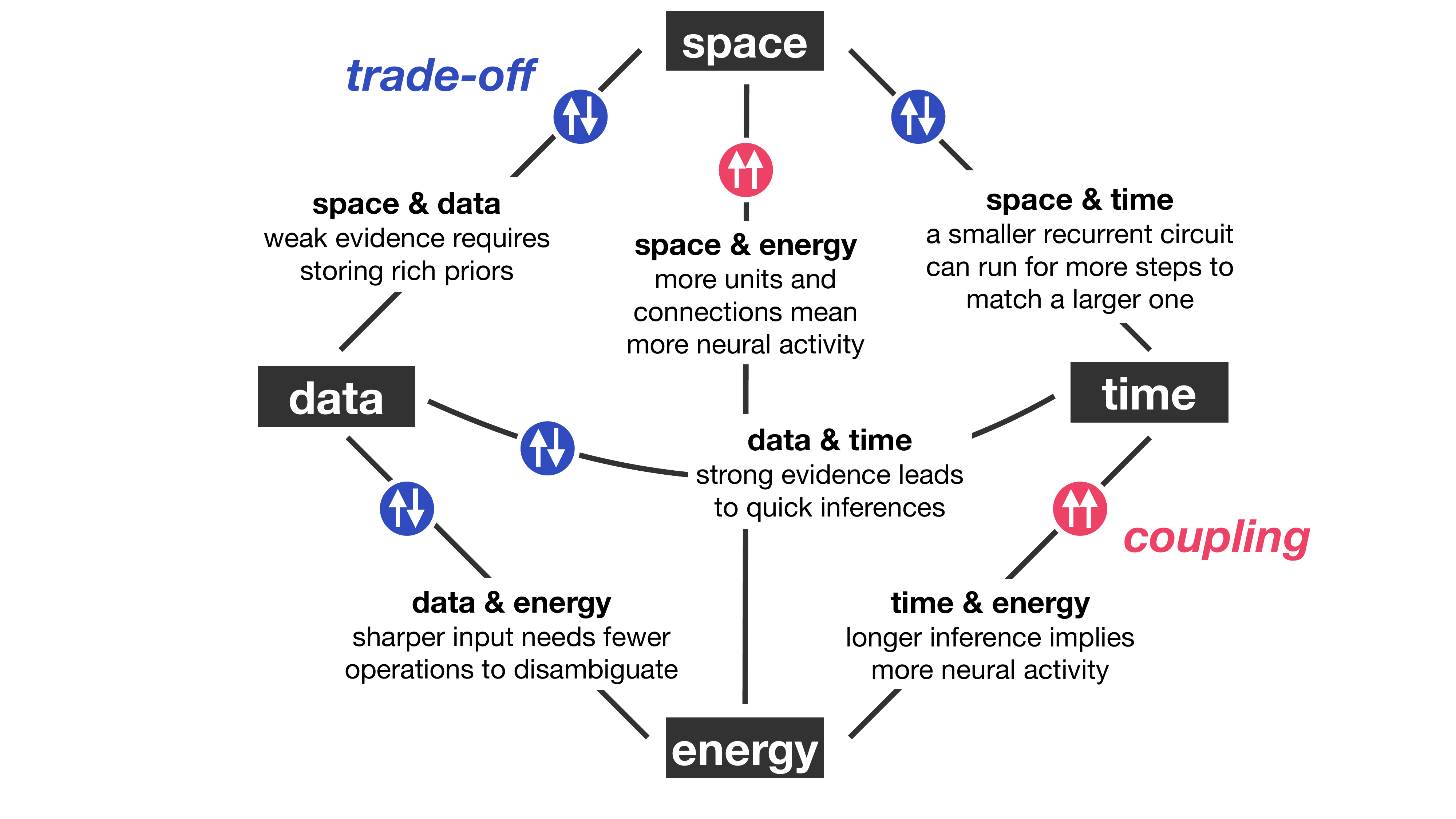}
    \end{minipage}
    \par\vspace{1em}
    \caption{%
    \textbf{The multi-resource cost (MRC) framework.}
    \textbf{a}
    The framework combines performance and the costs of all four computational resources into a single objective.
    As a starting point, we propose differentiable costs, linear scalarization (a weighted sum), and gradient-based optimization via backpropagation.
    The framework is also compatible with nonlinear cost combinations (e.g., Chebyshev scalarization\autocite{steuer1983interactive}; Box~\ref{box:pareto}) and with optimization methods beyond backpropagation (e.g., evolutionary algorithms).
    \textbf{b}
    Rather than being fixed in advance, the computational graph emerges (is ``grown'') through optimization based on the task and the resource prices $\lambda$.
    Left: The space of possible computational graphs can be conceptualized as an infinite lattice, extending in the space of resource use (here breadth, depth, and time\autocite{butkus2026growingneuralnetworkbreadth}).
    Right: Each model instance is then a finite subset of the infinite lattice with its own profile of resource use.
    \textbf{c}
    Pairwise trade-offs and couplings between space, time, energy, and data.
    Opposed arrows (blue) indicate a \textit{trade-off}: one resource can substitute for the other at constant performance.
    Aligned arrows (red) indicate a \textit{coupling}: using more of one resource entails using more of the other.
    The arrows indicate only the typical relationship; whether two resources couple or trade off in practice can depend on the architecture.
    }
    \label{fig:mrc}
\end{figure}

As a starting point, the joint objective can be a weighted sum of terms for performance, space, time, energy, and data (Fig.~\ref{fig:mrc}a), where each weight ($\lambda$) is the price of a resource.
Prices should reflect how strongly each resource affects fitness (expected reproductive success) in the animal's niche.
For instance, predation pressure may raise the price of time, whereas food scarcity may raise the price of energy\autocite{padamsey2022neocortex}.

Neural network models of the brain typically fix the architecture by hand\autocite{richards2019deep, doerig2023neuroconnectionist}.
The MRC framework instead lets the architecture \emph{emerge} through optimization, ``growing'' computational graphs along every dimension of resource use (Fig.~\ref{fig:mrc}b).
Conceptually, every candidate solution uses part of an unbounded superset of computational elements, an infinite ``lattice''\autocite{butkus2026growingneuralnetworkbreadth} of units and connections (space), processing steps (time), and sensor elements (data), whose activity entails energy use.
In practice, we can implement a sufficiently large finite superset and then let the task and the resource prices together determine how much of this lattice is used.
For instance, costs that rise with layer index, channel rank, or time step drive the corresponding weights and outputs to zero\autocite{butkus2026growingneuralnetworkbreadth}.
The remaining network is the architecture that emerges.

Letting the architecture emerge matters because a single-resource objective is often well-posed only when another resource has been fixed by hand.
Consider sparse coding, where an activity penalty yields receptive fields resembling those of V1 simple cells\autocite{olshausen_emergence_1996}.
There, the modeler sets the number of units in advance.
If the network were free to grow, the activity penalty would favor ever more units, each firing ever more rarely, until each stimulus had a dedicated unit.
A shared code, in which each neuron responds to several stimuli, becomes optimal only when each neuron also carries a resting cost\autocite{johnston2020nonlinear}.
Classic efficient-coding analyses included such a per-neuron resting cost\autocite{levy_energy_1996,balasubramanian_metabolically_2001,perge2009optic}, but treated one neuron at a time, leaving open why a circuit has a particular size.

The MRC framework lets us explore how resources interact (Fig.~\ref{fig:mrc}c).
Two resources \emph{trade off} when one can compensate for a reduction of the other to maintain the same task performance.
For instance, a smaller recurrent network can match a larger one by running for more time steps, trading space for time\autocite{butkus2026growingneuralnetworkbreadth}.
Two resources are \emph{coupled} when using more of one requires more of the other.
For example, adding neurons and connections (space) increases resting-potential costs and tends to increase the total energy needed for spikes and synaptic transmission.

However, whether two resources trade off or couple can depend on the architecture.
Space and energy are typically coupled, but more neurons can also bring energy savings by enabling the same information to be conveyed by a sparser code.
Similarly, at a larger scale, a mixture-of-experts network, which activates only the few subnetworks needed for each input\autocite{du2022glam}, can grow in size without a proportional increase in activity.
Time and energy are usually coupled too, but can trade off: transmitting information at a higher rate costs more energy per bit\autocite{laughlin_metabolic_1998, balasubramanian_metabolically_2001}, so speed can sometimes be bought with energy.
Rather than assuming these relationships, the MRC framework lets them emerge from optimization under a given task and set of prices.

\begin{mrcbox}[label=box:mrc-historical, sharp corners]{Historical examples of multi-resource trade-offs in neural design}

\small

Over a century ago, Cajal proposed that neural morphology follows ``laws of economy of space, time and conductive matter'' (ref.~\citenum[pp.~102--105]{cajal1999texture}).
For instance, he compared the spinal ganglia (clusters of sensory cell bodies beside the spinal cord) of fish and mammals.
In fish, the fibers carrying signals from the body to the spinal cord wind between the tightly packed cell bodies that sit in their path.
In mammals, the cell bodies are instead positioned at the edge of the ganglion and the fibers run straight through the middle, so signals arrive sooner.
However, each cell body now needs its own side branch to its fiber.
Cajal called this branch ``an almost superfluous conductor'' and concluded that the arrangement sacrifices ``economy of matter in favor of economy of time.''

A similar interplay between space, time, and energy is evident in 
comparative measurements of white matter across mammals\autocite{wang2008functional}.
Myelination speeds conduction and lowers the energy cost of each spike; widening the axon speeds conduction further.
However, both cost volume, which grows with the square of the axon's total diameter, including its myelin.
Widening every axon enough to hold conduction delays constant in a larger brain would, therefore, be unaffordable in space.
Instead, brains use a heterogeneous population, where most axons stay thin (compact but slow), while a small subpopulation of large myelinated axons scales up with brain size, keeping the fastest cross-brain conduction times near 1–5 ms.
As brains grow (from shrew to whale), the population as a whole also shifts toward myelination, which keeps the metabolic rate per unit volume within budget.

Primate vision demonstrates interactions between all four resources.
Obtaining more sensory \textit{data} by sampling the whole visual field at the density of the fovea (the high-resolution center of the retina) would require vastly more photoreceptors and optic-nerve fibers, and a larger visual cortex (\textit{space}).
The additional components would also require additional \textit{energy}.
To conserve the number of photoreceptors and optic-nerve fibers, the primate visual system could sample a smaller portion of the visual field at foveal resolution or the whole visual field at a uniform lower resolution, giving up field of view or peak resolution, respectively.
Instead, the retina samples finely at the center and coarsely elsewhere, accepting poorer data in the periphery.
Visual cortex likewise magnifies the fovea and compresses the periphery.
The savings in sensory data, space, and energy, are paid for in \emph{time}, by moving the eyes to bring the fovea to each region of interest in turn.
In practice, a foveated sensor array with eye movements can approach the performance of uniform high-resolution processing at a fraction of the computational cost\autocite{akbas2017object}, and vision models that use biology-inspired foveated sampling and cortical magnification can approach uniform-resolution recognition accuracy with far fewer pixels and computations\autocite{blauch2026fovi, fry2026active}.

\end{mrcbox}

\subsection*{Familiar concepts as multi-resource cost trade-offs}

The MRC framework brings several familiar concepts and distinctions under a single perspective.
For example, in statistics, the computation a procedure requires trades off with the amount of data it needs to reach a given performance (computational vs. statistical efficiency)\autocite{chandrasekaran2013computational, jordan2013statistics}.
When data are plentiful but energy and/or time are limited, a statistically less efficient but computationally cheaper procedure may yield higher performance.
In this prior work, computation is measured as the total number of operations, which on a serial computer determines run time and, roughly, energy use.
In parallel systems such as biological and artificial neural networks, the number of sequential steps and the total amount of activity come apart and should be treated as separate resources (time and energy, respectively), alongside space.
Each of these resources can then trade off against data in its own way.
For instance, more data might allow a circuit to reach the same performance in fewer steps, or with sparser activity.

Neurons operate on a timescale of milliseconds, so cognitive processes like visual recognition that take less than a second can involve only around a hundred sequential steps. The influential ``100-step program'' constraint\autocite{feldman1982connectionist, feldman1985connectionist} led to the conclusion that visual processing must involve considerable parallelism\autocite{rumelhart1986general}.
The MRC framework casts parallel processing as a trade-off between space and time: more units working at once reach an answer in fewer sequential steps. Note, however, that while any parallel computation can be sequentialized, the reverse is not true because steps in the sequence may require previous results.
By letting the architecture emerge under different resource prices, the MRC framework lets us study the full spectrum of solutions, from highly parallel to highly serial, and ask how parallelism interacts with energy and data resource costs too.

A related idea is amortization, that is, investing computation once, during learning or earlier inferences, so that its cost is spread across many later inferences \autocite{gershman2014amortized, dasgupta2021memory, peters2024does}.
What is reused can range from stored answers to learned mappings, proposals, or heuristics that replace or speed up iterative inference.
At inference, amortization is itself a trade-off between resources: what is stored occupies space but saves time and energy, as when a child learns a multiplication table or cached action values stand in for deliberative planning \autocite{daw2005uncertainty}.
Within the MRC framework, how much to store and how much to compute becomes a question of the relative prices of space, time, energy, and data.

\subsection*{Trial-adaptive use of resources}\label{section:adaptive-use-of-resources}

For some resource costs (wiring, sensor fidelity), the amount of the resource that is used depends on the architecture.
This is a product of evolution and learning that can only adapt at a large timescale.
Other resources, such as the time spent on recurrent computation and the firing rates employed for computation, can be adapted from trial to trial, reflecting the current availability of time and energy, and the currently required accuracy and precision of inference or control.
The trial-adaptive use of computational resources is underexplored in cognitive computational neuroscience.

Attention has long been understood as the flexible allocation of limited computational resources \autocite{kahneman1973attention, norman1975data, lindsay_attention_2020, belledonne2026adaptive}.
Within our framework, attention can be reinterpreted as the set of control mechanisms within the neural circuit that enable adaptive and effective use of time, energy, and data.
Time and energy are most straightforwardly adaptable: the neural circuit can draw on more processing steps for harder inputs\autocite{graves_adaptive_2016, spoerer2020recurrent, butkus2026growingneuralnetworkbreadth} or reallocate spikes toward relevant signals, raising their signal-to-noise ratio while suppressing the rest\autocite{butkus2026attention}.
Data can also be controlled through active sampling.
For instance, when an input is ambiguous, the animal can gather more evidence by directing the fovea to informative locations or by making additional fixations\autocite{najemnik_optimal_2005, callaway2021fixation}.

The capacity to use resources adaptively comes with its own costs. For example, attentional control requires energy to compute what should be attended\autocite{butkus2026attention} and additional top-down connections (space) to deliver the attentional signal.
Computing the attentional signal also takes time, although focusing processing on relevant inputs may speed inference.
Whether adaptive allocation pays off depends on whether the savings outweigh the costs of control.
Selective attention can yield a net energetic benefit even after paying for control\autocite{butkus2026attention}, but a fuller accounting should price in the added connections and time.

Resource use can also adapt to changing prices of resources.
For example, the arrival of a predator can cause a sharp increase in the price of time, because slow perception and decision-making can lead to death.
Energy can likewise become more expensive, as when an animal is hungry or when the battery of a phone running a neural network is nearly empty.
Brains adapt to such changes on multiple timescales.
For instance, when time pressure changes, people shift their speed--accuracy trade-off\autocite{wickelgren1977speed, bogacz2006physics,spoerer2020recurrent}, and during prolonged food scarcity, the mouse neocortex reduces coding precision to save energy\autocite{padamsey2022neocortex}.
Within the MRC framework, we can sample $\lambda_\text{time}$, $\lambda_\text{energy}$, and $\lambda_\text{data}$ during training\autocite{dosovitskiy2019you, navon2021learning}. If we inform the model about the current prices via additional inputs, it can learn to adapt its computations to minimize the overall cost.
For example, a network with attentional mechanisms trained under a distribution of energy prices $\lambda_\text{energy}$ can dynamically adjust its energy use\autocite{butkus2026attention}.

Trial-adaptive resource use is also an active research direction in AI.
Reasoning language models increasingly expose an ``effort setting'', where a single model can be trained to respect a requested reasoning budget\autocite{aggarwal2025l1}.
In MRC terms, this amounts to changing $\lambda_\text{time}$ and $\lambda_\text{energy}$.
Adaptivity can also be built into the architecture.
Learned routers can decide how much computation each token receives\autocite{raposo2024mixture, bae2026mixture}, and a mixture-of-pathways model that prices the use of larger experts develops brain-like pathways in which harder tasks recruit more complex experts\autocite{cook2026brain}.

\subsection*{Growing a network under multiple resource costs}\label{section:growing-a-network-under-multiple-resource-costs}

Optimizing a neural network model to balance multiple resource costs requires that we express the costs as a function of the architecture and the expected activity (firing rates and synaptic transmission) in an environment (distribution of stimuli). 
Many of the resource costs we wish to balance can be expressed using differentiable functions.
This is advantageous because it enables efficient optimization using backpropagation, which scales to large models and complex cognitive tasks.
However, many resource measures (e.g., the number of active units or processing steps, or whether a photoreceptor is present) are discrete, requiring differentiable surrogates, such as stochastic gates that approximate an $L_0$ penalty\autocite{louizos2018learning}, continuous relaxations of discrete choices\autocite{jang2017categorical, maddison2017concrete}, or surrogate gradients for spiking networks\autocite{neftci2019surrogate}.

Where compelling differentiable cost functions are not available, we can use gradient-free optimization procedures, such as evolutionary algorithms\autocite{stanley2002evolving, stanley2019designing}, Bayesian optimization\autocite{snoek2012practical}, or REINFORCE\autocite{williams1992simple}, which has been used to learn where to fixate\autocite{mnih2014recurrent} and which model components to activate\autocite{bengio2015conditional}.
Evolutionary and reinforcement-learning methods have both been used for neural architecture search\autocite{zoph2017neural, real2019regularized}.
They scale poorly to millions of parameters but can work well for a few discrete choices, such as the number of layers, units, or time steps.
A natural hybrid approach, reminiscent of the interplay between evolution and learning, searches over architectures in an outer loop using gradient-free optimization while training weights in an inner loop by backpropagation.

\begin{mrcbox}[label=box:pareto, sharp corners]{Finding neural network solutions with multi-objective optimization}
\vspace{-5mm}
\small
When the costs of a neural network solution $\theta$ can be converted to a single common currency, the multi-objective optimization problem reduces to minimizing a single scalar loss $\mathcal{L}(\theta)$.
The simplest such \textit{scalarization} is the weighted sum in
Fig.~\ref{fig:mrc}a:
\[
\mathcal{L}(\theta)=\sum_{c=1}^{C}\lambda_c\,\mathcal{L}_c(\theta),
\qquad \lambda_c>0 \;\; \forall c,
\]
where the costs $\mathcal{L}_c$ comprise task performance and the four resources, and each weight $\lambda_c$---a ``price'' for that resource---is the rate at which cost $c$ converts into the common currency.
If the weights are uncertain, we can train many models, each with a different weight vector $(\lambda_1,\dots,\lambda_C)$.

However, in general, the overall cost may not be a linear function of the individual costs.
For example, the cost of energy may be linear in some range but change slope when demand becomes too large, because a different metabolic process must then supply the energy, and we may not know this form in advance.
The individual costs may also interact in ways that are hard to anticipate: a fast response to a predator is only valuable if it is also correct, so the overall cost may depend on accuracy and speed jointly, for example through their product.
Weighted sums of the costs, for any choice of weights, can then miss the solution that is optimal under the true, unknown cost.

To meet this challenge, we can consider a much richer family of scalarizations, assuming only that the overall cost is strictly increasing (but not necessarily linear) in each individual cost.
The solutions that are optimal under at least one member of this family are exactly the \textit{non-dominated} solutions.
Solution 1 is dominated by solution 2 if solution 2 is at least as good on every objective and strictly better on at least one.
The set of non-dominated solutions is known as the \textit{Pareto} set, and its members as \textit{Pareto-optimal}.

In optimizing a neural network model, we are not given a set of candidate solutions, but must find the set by optimization.
We would like to efficiently find solutions close to the Pareto set and be able to sample a diversity of them, including those that are hidden when considering only linear scalarizations.
One approach is to use the Chebyshev scalarization as the objective\autocite{steuer1983interactive}. This requires us to choose an ideal reference point $z_c$ for each cost indexed by $c$ (e.g., $z_c=0$ for the cross-entropy loss and costs that measure resources on a ratio scale) and recenter the costs on their reference points: $\mathcal{L}'_c=\mathcal{L}_c-z_c$. We also need to assume that the centered costs are non-negative. The Chebyshev scalarization can then be written as the maximum of the weighted costs:
$$
\mathcal{L}(\theta)=\max_{c}  \lambda_c \mathcal{L}'_c(\theta)
$$
In practice, we may add $\rho \sum_c \lambda_c \mathcal{L}'_c(\theta)$ to this loss, with a small weight $\rho$, to break ties. Optimizing neural network models with the Chebyshev scalarization, using a different strictly positive weight vector $(\lambda_1,\lambda_2,..\lambda_C)$ for each training run, enables us to find a diversity of Pareto-optimal solutions, which may implement qualitatively different computational mechanisms.
\end{mrcbox}

Backpropagation requires a single scalar objective.
We can combine the multiple resource-specific cost terms into a single overall MRC objective (\textit{scalarization}).
The weighted sum (Fig.~\ref{fig:mrc}a), where each weight is the price of a resource, provides a starting point that naturally captures trade-offs between resource costs.
However, the actual cost to the animal may not be a weighted sum of the individual costs (Box~\ref{box:pareto}).
For example, there may be hard limits (constraints) on some of the resources that cannot be exceeded at any price.
Constraints and interactions among resources can be expressed using a nonlinear scalarization.
For gradient-based optimization, hard resource limitations can be imposed by adjusting the price for that resource during training until the constraint is met\autocite{platt1987constrained, gallego2022controlled, ramirez2025position}.

In addition to optimizing a model for a single overall cost function that expresses the problem for an animal in its particular ecological niche, we may be interested in finding a set of neural network solutions that are optimal for different combinations of the individual resource cost terms. We can optimize many models using different weights for the linear combination.
A more ambitious goal is to find the set of solutions that contains the optimum of any scalarization that is strictly increasing in each of the individual costs.
This set of solutions is known as the
Pareto set (the set of non-dominated solutions).
Using only weighted sums can miss trade-offs (non-convex regions of the Pareto front\autocite{das1997closer}), motivating the use of the Chebyshev scalarization\autocite{steuer1983interactive} with different weight vectors (Box~\ref{box:pareto}).

Biological neural systems are subject to various sources of noise, including sensory, cellular, electrical, synaptic, and motor noise\autocite{faisal_noise_2008}.
To make our proposed costs for action potentials and synaptic transmission meaningful, we should incorporate noise into our neural network models, for example by injecting noise into preactivations\autocite{butkus2026attention}.
Without noise, the network can scale down the activity of a layer and compensate with larger weights downstream\autocite{butkus2026attention}, preserving its function while appearing to save energy.
Noise closes this loophole.
A signal scaled down to the level of the noise is lost, so a small activity magnitude genuinely means that less energy is used.

\section*{Outlook}\label{section:discussion}

Our framework connects two long traditions of resource-constrained accounts of intelligence.
The first, in cognitive science and economics, includes bounded rationality\autocite{simon1957models}, bounded optimality\autocite{russell1995provably}, rational inattention\autocite{sims2003implications}, computational rationality\autocite{gershman_computational_2015}, and resource rationality\autocite{lieder_resource-rational_2020}.
These accounts engage rich cognitive tasks but treat resources abstractly, for instance as the number of samples or the precision of a representation, operating at Marr's computational and algorithmic levels\autocite{marr1982vision, griffiths2015rational}.
The second, in neurobiology and computational neuroscience, includes Cajal's laws of economy\autocite{cajal1999texture}, wiring economy\autocite{chklovskii_wiring_2002, bullmore_economy_2012}, efficient coding\autocite{barlow1961possible, levy_energy_1996}, and the principles of neural design\autocite{sterling_principles_2015}.
These accounts engage physical resources such as volume and energy, closer to the implementational level, but typically in single neurons, small circuits, or simple tasks.
Task-performing neural networks optimized under multiple resource costs offer a bridge between these traditions, explaining performance of cognitive tasks of the first tradition while accounting for the biologically grounded costs of the second.
The MRC framework, thus, connects the cognitive and neuroscientific traditions within cognitive computational neuroscience\autocite{kriegeskorte_cognitive_2018}.

Multi-resource cost optimization should yield better models of brain computation. A brain, to a large extent, owes its structure to the resource pressures under which it has evolved and developed.
A model optimized using an MRC objective that captures the pressures faced by an animal species in its ecological niche should better explain brain structure and function for that species.
Optimizing models with MRC objectives is attractive from the perspective of the ``contravariance principle'', which holds that the more constrained a problem, the fewer solutions it admits, so that models and brains solving it are more likely to converge\autocite{cao2024explanatory}.
Resource costs can narrow the solution space, reducing various well-known degeneracies of neural network solutions\autocite{grigsby2023hidden,maheswaranathan2019universality,
zhong2023clock,cooper2021global,damour2022underspecification,
huang2025measuring}.
Costs on neural activity and weights can also constrain the code of individual neurons beyond what the task alone determines\autocite{whittington2023disentanglement} and regularize neural population representational geometries\autocite{kriegeskorte_neural_2021}.

Resource costs can also create new degeneracies, where multiple solutions yield the same overall cost.
At first glance, this might seem to undercut our argument.
For example, if we impose a cost on belief precision, the unique Bayes-optimal solution to a control problem can give way to a manifold of equivalent solutions that differ in how they combine imperfect inference with compensatory control\autocite{olivos2026principles}.
However, such degeneracies do not make resource-constrained models worse models of brain computation.
A model that ignores the cost of computation may yield a unique, Bayes-optimal, solution, but the animal's brain may implement a more frugal algorithm that respects its limitations in terms of space, time, and energy.
If we engage resource constraints in modeling, neural and behavioral data can distinguish these possibilities.

The MRC framework also opens up new avenues of inquiry for inter-species-comparative cognitive computational neuroscience.
A model optimized for a given task offers no account of why and how \emph{different species} may solve the same task with different neural designs.
Within our framework, an ecological niche can be expressed as a task objective term and an MRC objective term that captures the joint cost of computational resources.
Some earlier work points in this direction.
For instance, mouse visual cortex is better captured by shallow, low-resolution networks than by the deep, high-resolution networks that model the primate ventral stream, consistent with a visual system adapted to limited resources\autocite{nayebi2023mouse}.
By letting such architectural features emerge from MRC objectives rather than choosing them by hand, our framework can predict how neural design should change with the parameters of the MRC objective (e.g., the prices of different resources).
For instance, as brains grow larger, conduction delays across the brain rise unless axons are widened at a steep cost in space.
Networks grown under these joint costs should therefore increasingly keep time-critical computations local, offering a computational test of the hypothesis that hemispheric specialization arises from slow interhemispheric communication\autocite{ringo1994time}.
We can also, conversely, infer an organism's resource prices from its behavior and neural activity, much as inverse rational control infers an agent's internal model and subjective rewards\autocite{kwon2020inverse, wu2020rational} from its behavior.
Prices inferred from one kind of evidence, such as behavior or metabolic measurements, could then be used to predict another kind of evidence, such as neural architecture or tuning.

Multi-resource cost optimization could also guide the design of efficient AI.
On current hardware, the relevant costs are latency, memory, and data movement, which can be measured on the target device and optimized jointly with accuracy\autocite{cai2018proxylessnas}.
On neuromorphic hardware, whose event-driven designs spend energy in proportion to spikes and synaptic events\autocite{kudithipudi2025neuromorphic}, the biologically grounded energy costs apply more directly. Neural network models could be grown using MRC objectives in simulation and then deployed on neuromorphic chips\autocite{sorbaro2020optimizing}.
The MRC framework also promises a more thorough quantitative understanding of engineering solutions that evolution discovered under joint resource pressures, such as foveated vision, which has recently received renewed interest in computer vision\autocite{schmidt2025segment,gizdov2025seeing,
min2026foveated,hassler2026foavis,pramod2026foveation, blauch2026fovi, fry2026active}.

Here, we focused on resource costs at the timescale of inference.
Future work should also account for resources at the timescale of \textit{learning}.
Meta-learning offers a route to defining and optimizing such costs, because it treats the learning process itself as the object of optimization\autocite{andrychowicz2016learning, hospedales2021meta}.
Accounting for resources required for learning would bring additional evidence to bear, such as data on the energetics of learning\autocite{xue2026learning}, thus further constraining the hypothesis space of biological neural computation.
The timescales of learning and inference also interact.
Amortized inference, for example, invests resources during learning to render later inference faster and cheaper.
The MRC framework makes it possible to ask how a system should divide its resources between learning and inference.

Most ambitiously, the MRC framework could be extended beyond network parameters to optimize individual units (whose design has already been shown to reflect resource costs\autocite{hasenstaub2010metabolic, cuntz2010one}), supporting infrastructure, and even the bodies that neural computation serves to control and is embedded in.
For instance, the vasculature could be co-optimized with the neural circuits it supplies.
Blood delivery is slow and spatially coarse relative to neural activity.
This may favor co-locating components that are active together, which could explain aspects of functional specialization in cortex.
Similarly, bodies and brains could be co-optimized in simulation to find solutions to adaptive challenges\autocite{fonseca2012metabolic, Brooks1991Intelligence, ChielBeer1997Brain, Thelen2001Dynamics, OReganNoe2001Sensorimotor, Wilson2002Six, Barsalou2008Grounded, Barsalou2020Challenges, Schaffer2026Embodied, Gupta2021Embodied, Aldarondo2024Virtual, rothkopf2007task}.

Rather than optimizing task performance alone or engaging one resource cost at a time, the MRC framework asks how multiple resource costs jointly shape neural computation.
Conceptually, it opens the door to new explanations of brain structure and function. Practically, it offers a tractable method for the discovery of candidate neural network solutions to complex cognitive problems. These candidate solutions provide testable computational hypotheses for cognitive computational neuroscience. The MRC framework can help us understand why different species arrive at different solutions and which mechanisms are viable in a particular ecological niche. More ambitiously still, it offers a path toward understanding  how animal brains achieve so much with so little, and how to build similarly resource-efficient AI.
If intelligence is the ability to achieve goals with limited and costly resources, then understanding it requires asking not just for a computational solution, but for one that is efficient in its use of space, time, energy, and data.

\printbibliography[title={References}]

\newpage

\section*{Acknowledgments}
We thank Kwabena Boahen, Dmitri B. Chklovskii, Simon Laughlin, and Hadi Vafaii for presentations to the multi-resource cost optimization working group at the NSF AI Institute for Artificial and Natural Intelligence (ARNI), all working group participants for helpful discussions, and Savannah Smith for helping organize the writing sessions for this article.
V.B. thanks Peter Sterling for many conversations and insights.

This work is supported by the funds provided by the National Science Foundation and by DoD OUSD (R\&E) under Cooperative Agreement DBI-2229929 (The NSF AI Institute for Artificial and Natural Intelligence).
T.C.K. is supported by the European Research Council (ERC) project TIME (101039524).
G.W.L. is supported by NSF grant 2433429.
X.P. and P.R.S. are supported in part by the Air Force Office of Scientific Research under award number FA9550-26-1-0004.
X.-X.W. is supported by a Sloan Research Fellowship.

\section*{Author contributions}

E.B. and N.K. conceived the framework and drafted the manuscript.
All authors contributed to discussions, writing, and editing.

\section*{Competing interests}
N.M.B. is employed by NVIDIA, which develops chips, models, and software of commercial relevance to resource-constrained AI.
X.P. consults for Flourishing Technologies.
The other authors declare no competing interests.

\end{document}